\documentclass[11pt,a4paper]{article}
\usepackage[utf8]{inputenc}
\usepackage[LGR,T1]{fontenc}
\usepackage[greek,english]{babel}
\usepackage{centenary}
\usepackage[numbers,sort&compress]{natbib}
\usepackage[unicode,colorlinks,linkcolor=Rubric,citecolor=Rubric,urlcolor=Rubric]{hyperref}
\hypersetup{
  pdftitle={Dualities of Wave–Particle Duality, or 100 Years of (Mature) Quantum Mechanics},
  pdfauthor={Rafał Demkowicz-Dobrzański},
  pdfkeywords={quantum mechanics, history of quantum mechanics, interpretations of quantum mechanics}
}
\newcommand{\doi}[1]{doi: \href{https://doi.org/#1}{\nolinkurl{#1}}}
\newcommand{\openone}{\mathbf{1}}

\title{Dualities of Wave--Particle Duality,\\[3pt]\subtitleline{or 100 Years of (Mature) Quantum Mechanics\thanks{English version of the essay \emph{Dualizmy dualizmu korpuskularno-falowego, czyli 100 lat (dojrzałej) mechaniki kwantowej} published in \href{https://www.ptf.net.pl/PF77/4/2}{\emph{Postępy Fizyki} \textbf{77}, no.~4, pp.~2--8 (2026)}. Translated into English with the help of GPT Astra. The quotations from German sources follow the English translations cited below.}}}
\author{Rafał Demkowicz-Dobrzański\\[3pt]
  \small\itshape\color{Muted} Faculty of Physics, University of Warsaw, Poland}
\date{}

\begin{document}
\maketitle
\begin{abstract}
The centenary of mature quantum mechanics provides an opportunity to examine several facets of the duality that has accompanied the theory since its inception. I retrace the path from Planck’s quantum hypothesis and wave–particle duality to two distinct approaches to formulating the new mechanics: Heisenberg’s matrix mechanics and Schrödinger’s wave mechanics. Particular attention is paid to the analogy between wave optics and geometrical optics, and to its role in the reasoning that led to the Schrödinger equation. Finally, I focus on the interpretational challenges of quantum mechanics, with particular emphasis on the duality arising from the distinction between the observer and the observed.
\end{abstract}

\chaptertitle{The early years of quantum mechanics}{1900--1925}{Wave--particle duality}

Quantum mechanics dates back to 1900, when Max Planck, in an act of scientific desperation, assumed that matter and radiation exchange energy in indivisible packets, or quanta~\cite{Planck1900}. What drove him to such lengths? Try as he might, he could not get classical statistical physics and electrodynamics to yield the law governing the radiation emitted by hot bodies. With this seemingly innocent assumption he could explain why electromagnetic waves of very high frequencies do not dominate the spectrum, thus averting the so-called ultraviolet catastrophe. The key was to assume that the energy of a packet is proportional to the frequency $\nu$ of the emitted radiation,
\begin{equation}
E = h \nu,
\end{equation}
where $h$ is what we now call Planck's constant.\footnote{Since 20 May 2019, we have ``known'' the exact value of Planck's constant, $h=6.62607015\times10^{-34}\,\mathrm{J\,s}$. It now underpins the definition of the kilogram, having put the venerable platinum--iridium cylinder in Sèvres out to pasture~\cite{BIPM2018}.}
It was still quite a step from there to saying that ``light is made up of particles''. Einstein took that step in 1905 with his light quantum hypothesis~\cite{Einstein1905}.

The light quantum, now known as the photon,\footnote{Gilbert Newton Lewis proposed the name ``photon'' in 1926~\cite{Lewis1926}.} gave us a convincing explanation of the photoelectric effect~\cite{Einstein1905}, the Compton effect~\cite{Compton1923} and a good many other phenomena. But how was one to justify the quantisation of energy within the realm of classical physics?

Physicists came up with a whole assortment of rules for quantisation. Used in conjunction with the familiar equations of classical physics, they did quite well in some cases. They gave discrete energies in Bohr's planetary model of the atom~\cite{Bohr1913}, and Sommerfeld's relativistic extension of the model even reproduced the fine structure of the hydrogen spectrum~\cite{Sommerfeld1916II}.\footnote{For a system with one degree of freedom and canonical variables $(q,p)$, the Bohr--Sommerfeld rule states that the allowed closed orbits in phase space must satisfy $\oint p\,dq=nh$, where $n$ is an integer.} The trouble was that this classical--quantum hybrid lacked a sound theoretical foundation. The Bohr--Sommerfeld quantisation rules~\cite{Sommerfeld1916} worked surprisingly well, but one had to take them on faith. Apart from this little quantum embellishment, the entire calculation was classical.

Technical difficulties aside, there was something decidedly uncomfortable about being unable to give a straight answer to a fairly basic question. \emph{What, after all, is light?} On the one hand, we use Maxwell's equations to describe it as an electromagnetic wave. On the other, it delivers energy to matter in packets, often absorbed at quite well-defined points in space. One can hardly help thinking of particles.\footnote{There is an irony here. Already in the early days of optics, Newton had championed the particle nature of light and Huygens the wave nature. Just when the interference experiments of the nineteenth century seemed to have settled the matter once and for all in favour of waves, nature reminded us that there are more things than are dreamt of by philosophers. After the discoveries of twentieth-century quantum physics, neither side can quite claim victory.}

Thanks to a bold hypothesis of Louis de Broglie~\cite{deBroglie1925}, this discomfort, popularly known as \emph{wave--particle duality}, spread to the whole of physics. As far as this duality was concerned, de Broglie saw no fundamental difference between light and matter. If light, traditionally thought of as ``all wave'', could behave like a stream of particles, why shouldn't material particles behave like waves? The experimental answer came in 1927. Davisson and Germer observed electron diffraction from a nickel crystal~\cite{DavissonGermer1927}. Independently, G.~P. Thomson and A.~Reid obtained diffraction rings by sending electrons through a thin film of celluloid~\cite{ThomsonReid1927}. Later that same year, Thomson reported the effect with thin platinum films~\cite{Thomson1927}.

\chaptertitle{Quantum mechanics comes of age}{1925--1926}{Dual paradigms of Heisenberg and Schrödinger}

In 1925 and 1926, Schrödinger~\cite{Schrodinger1926I,Schrodinger1926II,Schrodinger1926III,Schrodinger1926IV}, on the one hand, and Heisenberg, Born and Jordan~\cite{Heisenberg1925,BornJordan1925,BornHeisenbergJordan1926}, on the other, published a series of remarkable papers. Both parties had the same aim. They wanted a consistent, general theory that would let them tackle whatever went on at the atomic scale without having to prop up classical physics with \emph{ad hoc} quantum crutches.

What I find particularly striking is how little the two approaches seemed to have in common. As we shall see in a moment, the physical intuitions behind them were worlds apart. Heisenberg replaced the description of particle trajectories by an algebra of amplitudes for transitions between atomic states. Schrödinger, thinking in terms of waves, went looking for a wave equation from which the allowed energies (possibly quantised) would emerge as eigenvalues. So even the struggle to come to grips with wave--particle duality had a duality all of its own!

\subsection*{Heisenberg's approach}

Heisenberg realised that in dealing with the microscopic world one should stick to what one could actually observe. Take the lines in an atomic spectrum. Their frequencies tell us the energy differences between stationary states of the atom. Here is the entire abstract of his first paper on the subject.
\begin{quote}
In this paper, we will attempt to achieve a quantum-theoretical mechanics that is based exclusively upon relationships between quantities that are observable, in principle.
\credit{W.~Heisenberg, 1925~\cite[p.~879]{Heisenberg1925}, trans. D.~H. Delphenich}
\end{quote}
He saw little physical sense in following the changing position of an electron as it went round its orbit in an atom. How, for a start, was one supposed to observe it?

\begingroup
\setlength{\abovedisplayskip}{7pt plus 1pt minus 3pt}
\setlength{\belowdisplayskip}{7pt plus 1pt minus 3pt}
We were used to thinking of position and momentum as properties of a particle, each with a definite value at any given instant. Heisenberg proposed to represent them by rather more elaborate mathematical objects. As Born and Jordan soon realised~\cite{BornJordan1925}, these were simply matrices. A classical relation between physical quantities now became a whole set of algebraic equations (usually infinitely many of them). Solving these equations gave the allowed, quantised energies of atomic systems.

In today's language, Heisenberg wrote down equations for the time evolution of the matrix elements of the position and momentum operators in the energy eigenbasis. The choice of basis was quite natural given his insistence on sticking to observable quantities. After all, what he had to go on were the observed frequencies of spectral lines produced by transitions between atomic energy levels.

The crucial novelty was that once you multiplied physical quantities as matrices, the order in which you multiplied them generally mattered. This noncommutativity played a key part in accounting for the quantisation of bound-state energies. You will, however, look in vain in Heisenberg's first paper for the famous commutation relation between position and momentum. Heisenberg was still appealing to Bohr--Sommerfeld quantisation~\cite{Heisenberg1925}. It was Born and Jordan who wrote down the relation~\cite{BornJordan1925}\footnote{To keep the formulae tidy, I use the modern notation $\hbar=h/(2\pi)$. Dirac introduced the symbol $\hbar$ only in 1930~\cite{Dirac1930}.}
\begin{equation}
\label{eq:com}
[\hat{q},\hat{p}] = i \hbar \openone.
\end{equation}

This line of work culminated in a joint paper by Born, Heisenberg and Jordan~\cite{BornHeisenbergJordan1926}, which one can regard as a full formulation of quantum mechanics as ``matrix mechanics''.

In the end the whole idea is disarmingly simple. Replace positions and momenta by operators satisfying~\eqref{eq:com}, bearing in mind that operators belonging to different degrees of freedom commute. Then do the same, consistently, for every other physical quantity expressed in terms of positions and momenta. Since $\hat q$ and $\hat p$ do not commute, we have to agree on an ordering convention. Symmetrising products of positions and momenta is perhaps the most natural way (though by no means the only one) of obtaining formally Hermitian expressions. Once we have settled on a convention, Hamilton's equations of classical mechanics retain their form, with operators standing in for the classical quantities.

Let $H(\boldsymbol q,\boldsymbol p)$ be the Hamiltonian of a system with any number of degrees of freedom, with $\boldsymbol q=(q_1,q_2,\dots)$ and $\boldsymbol p=(p_1,p_2,\dots)$. Hamilton's equations for the time derivatives of the coordinates and their conjugate momenta read
\begin{equation}
\label{eq:ham}
\dot{q}_i = \frac{\partial H(\boldsymbol{q},\boldsymbol{p})}{\partial p_i}, \quad \dot{p}_i = -\frac{\partial H(\boldsymbol{q},\boldsymbol{p})}{\partial q_i}.
\end{equation}
To make the transition to quantum mechanics, we use~\eqref{eq:com} to express formal differentiation of $\hat f=f(\hat{\boldsymbol q},\hat{\boldsymbol p})$ with respect to $\hat q_i$ or $\hat p_i$ in terms of a commutator with its canonical partner.\footnote{For simplicity, consider polynomials in the $\hat q_i$ and $\hat p_i$ with a fixed ordering of the factors, and differentiate using the product rule. For instance, $[\hat q_i^n,\hat p_i]=i\hbar n\hat q_i^{n-1}$.} We have
\begin{equation}
\frac{\partial{\hat{f}}}{\partial \hat{q}_i} \equiv -\frac{i}{\hbar}[\hat{f}, \hat{p}_i], \quad \frac{\partial{\hat{f}}}{\partial \hat{p}_i} \equiv \frac{i}{\hbar} [\hat{f}, \hat{q}_i].
\end{equation}
The quantum version of Hamilton's equations~\eqref{eq:ham} thus reads
\begin{equation}
\dot{\hat{q}}_i = \frac{i}{\hbar} [\hat{H}, \hat{q}_i], \quad \dot{\hat{p}}_i = \frac{i}{\hbar} [\hat{H}, \hat{p}_i].
\end{equation}
\postdisplaypenalty=10000
The two equations have exactly the same form. In fact, for any $\hat f=f(\hat{\boldsymbol q},\hat{\boldsymbol p})$ built out of these operators, we have
\begin{equation}
\keyequation{\frac{d\hat{f}}{dt} = \frac{i}{\hbar} [\hat{H}, \hat{f}].}
\end{equation}
We now call this the \emph{Heisenberg equation}.\par
\endgroup

As Paul Dirac pointed out as early as 1925~\cite[pp.~648--651]{Dirac1925}, there is a simple recipe for recovering the form of the classical equation of motion. Take off the hats and replace $\frac{i}{\hbar}[\hat H,\hat f]$ by the familiar Poisson bracket $\{f,H\}$. This observation lies at the heart of canonical quantisation, still very much in use today.

\subsection*{Schrödinger's approach}

Schrödinger started somewhere else altogether. What caught his imagination was an analogy with optics, or, to be more precise, with the relation between geometrical optics and wave optics.
\begin{quote}
[\ldots] we know to-day, in fact, that our classical mechanics fails for very small dimensions of the path and for very great curvatures. Perhaps this failure is in strict analogy with the failure of geometrical optics, i.e.\ ``the optics of infinitely small wave lengths'', that becomes evident as soon as the obstacles or apertures are no longer great compared with the real, finite, wave length. Perhaps our classical mechanics is the complete analogy of geometrical optics and as such is wrong and not in agreement with reality; it fails whenever the radii of curvature and dimensions of the path are no longer great compared with a certain wave length, to which, in $q$-space, a real meaning is attached. Then it becomes a question of searching for an undulatory mechanics, and the most obvious way is the working out of the Hamiltonian analogy on the lines of undulatory optics.
\credit{E.~Schrödinger, 1926~\cite[pp.~496--497]{Schrodinger1926II}, English translation~\cite[p.~18]{Schrodinger1928}}
\end{quote}
In the microscopic world, then, we must take the wave nature of matter seriously, just as we do for light in optics. On our everyday scale it passes practically unnoticed.

Schrödinger went straight back to Hamilton's formulation of classical mechanics, itself inspired by optics. Hamilton had realised that one could introduce a function $S(\boldsymbol q,t)$, now known as the action, and write the equations of motion in the form
\begin{equation}
\label{eq:hj}
\frac{\partial S\left(\boldsymbol{q},t\right)}{\partial t} + H\left(\boldsymbol{q},\boldsymbol{p} \right) =0, \quad p_i = \frac{\partial S\left(\boldsymbol{q},t\right)}{\partial q_i},
\end{equation}
where the momenta $p_i$ are given by the corresponding partial derivatives of $S$. They are no longer independent variables. In compact vector notation, $\boldsymbol p=\boldsymbol\nabla S$.

This is the Hamilton--Jacobi equation (not to be confused with Hamilton's equations~\eqref{eq:ham}!). Finding a complete solution $S(\boldsymbol q,t)$ is equivalent to solving for the particle's motion. In particular, if the Hamiltonian has no explicit time dependence, we can separate out the time dependence by writing\footnote{I use the same letter for the time-dependent action $S(\boldsymbol q,t)$ and for Hamilton's characteristic function $S(\boldsymbol q)$. The presence or absence of $t$ in the argument should make it clear which is which.}
\begin{equation}
S(\boldsymbol{q},t) = S(\boldsymbol{q}) - E t.
\end{equation}
This gives us the time-independent Hamilton--Jacobi equation,
\begin{equation}
\label{eq:hjnr}
H(\boldsymbol{q}, \boldsymbol{\nabla} S(\boldsymbol{q})) = E, \quad \frac{1}{2 m} \left[\boldsymbol{\nabla} S(\boldsymbol{q})\right]^2 + V(\boldsymbol{q}) = E.
\end{equation}
On the left I have written the general form. On the right, with an eye to what comes next, I have written it out for a nonrelativistic particle moving in a potential $V(\boldsymbol q)$.

Where does optics come in? At any given instant we can think of the surfaces $S=\mathrm{const}$ as wavefronts. The particle moves in the direction of the gradient of $S$ since, by~\eqref{eq:hj}, $\boldsymbol p=\boldsymbol\nabla S(\boldsymbol q)$.
In his first two papers~\cite{Schrodinger1926I,Schrodinger1926II}, Schrödinger explains how he got from the Hamilton--Jacobi equation to the famous equation that now bears his name (see also the account in~\cite{Birula}). I shall take the liberty of straying a little from the route Schrödinger actually took. I find the following line of reasoning a little more convincing, and I think it captures very well what he was after.

Let us start with optics. The stationary wave equation (the Helmholtz equation) for the spatial amplitude of a monochromatic scalar wave of frequency $\nu$ and speed $c$ in vacuum reads\footnote{We use a scalar model of a wave in an isotropic medium at rest whose properties do not change with time. For an electromagnetic wave this means ignoring vector effects and coupling between polarisations.}
\begin{equation}
\label{eq:rowfal}
\Delta u(\boldsymbol{q}) + k^2 n^2(\boldsymbol{q}) u(\boldsymbol{q}) = 0,
\end{equation}
where $k=2\pi\nu/c$ and the refractive index $n(\boldsymbol q)$ may vary from point to point. Let us write
\begin{equation}
\label{eq:wave}
u(\boldsymbol{q}) = A(\boldsymbol{q}) e^{i k s(\boldsymbol{q})},
\end{equation}
where $s(\boldsymbol q)$ is the optical \emph{eikonal},\footnote{The word \emph{eikonal} comes from the Greek \foreignlanguage{greek}{e>ik'wn} (\emph{eik\={o}n}), meaning ``image''.} $A(\boldsymbol q)$ is the slowly varying amplitude (the envelope) and $e^{iks(\boldsymbol q)}$ is the rapidly oscillating phase factor. We assume that the amplitude $A$, the refractive index $n$ and the gradient $\boldsymbol\nabla s$ all vary on a length scale $L$ much larger than the local wavelength. For $n$ of order unity this means $kL\gg1$. Substituting~\eqref{eq:wave} into~\eqref{eq:rowfal} gives, with the argument $\boldsymbol q$ suppressed,
\begin{equation}
 k^2 A\left[n^2-(\boldsymbol\nabla s)^2\right]
 +ik\left[2\boldsymbol\nabla A\cdot\boldsymbol\nabla s+A\Delta s\right]
 +\Delta A=0.
\end{equation}
In the short-wavelength limit we get an equation for $s$ by setting the coefficient of the highest power of $k$, namely $k^2$, equal to zero. We have just gone from wave optics to geometrical optics and arrived at the \emph{eikonal equation},
\begin{equation}
\label{eq:eikonal}
[\boldsymbol{\nabla} s(\boldsymbol{q})]^2 - n^2(\boldsymbol{q}) =0.
\end{equation}
In optics the local wave vector $\boldsymbol k(\boldsymbol q)=k\boldsymbol\nabla s(\boldsymbol q)$ is the gradient of the phase. It points along the light ray. Once we have solved for $s$ and specified the initial conditions, we can trace the path of a ray. Physically, we are looking at light on a scale on which its wave nature is no longer apparent. Keeping just the leading term in the wave equation leaves us with the familiar picture of light travelling along a well-defined path in space.

Put the eikonal equation~\eqref{eq:eikonal} next to the Hamilton--Jacobi equation~\eqref{eq:hjnr} and the analogy practically stares you in the face. The surfaces $s=\mathrm{const}$ in optics and $S=\mathrm{const}$ in mechanics both play the part of wavefronts. Their normals give us the direction of the ray in one case and of the particle's motion in the other, via $\boldsymbol k(\boldsymbol q)=k\boldsymbol\nabla s(\boldsymbol q)$ and $\boldsymbol p=\boldsymbol\nabla S(\boldsymbol q)$, respectively.

Now comes the interesting bit. Can we run the argument backwards? Can we find a wave equation that gives us the Hamilton--Jacobi equation~\eqref{eq:hjnr} to leading order, but whose full solution captures the wave nature of matter just as the Helmholtz equation captures the wave nature of light?

There is one small problem, though. In optics $s$ has the dimensions of length, so $ks$ is dimensionless and can serve as the phase of a wave. In mechanics the action $S$ has the dimensions of action (what else?), that is, energy times time ($\mathrm{J\,s}$). To make a dimensionless phase we need some natural constant with the dimensions of action. Luckily for Schrödinger, by then we had Planck's constant!\footnote{One can only speculate. Had Hamilton known of a natural constant with the dimensions of action, might he, just for the fun of it, have written down a wave equation for mechanics whose short-wavelength limit gave classical mechanics? Would we now be calling the Schrödinger equation ``Hamilton's wave equation''?}

Following this line of thought, we write the ``wave function of a mechanical system'' as\footnote{Dimensional analysis alone cannot tell us whether to divide the action by $h$ or, say, by $h/(2\pi)$. De Broglie's relation $p=h/\lambda$~\cite{deBroglie1925} settles the matter. The phase of a matter wave changes by $2\pi$ over one wavelength $\lambda$, so its gradient should be $\boldsymbol p/\hbar=\boldsymbol\nabla S/\hbar$. Hence the $S/\hbar$ in the exponent.}
\begin{equation}
\label{eq:psiapprox}
\psi(\boldsymbol{q}) = A(\boldsymbol{q}) e^{\frac{i }{\hbar} S(\boldsymbol{q})}.
\end{equation}
To find an equation for $\psi(\boldsymbol q)$, we reverse the argument that took us from~\eqref{eq:rowfal} to~\eqref{eq:eikonal}. We postulate a local, linear, second-order equation for matter waves, analogous to the Helmholtz equation,
\begin{equation}
\Delta \psi(\boldsymbol{q}) + K(\boldsymbol{q}) \psi(\boldsymbol{q}) = 0,
\end{equation}
where $K(\boldsymbol q)$, so far unknown, has the dimensions of inverse length squared. We want to find its form for a given energy $E$.

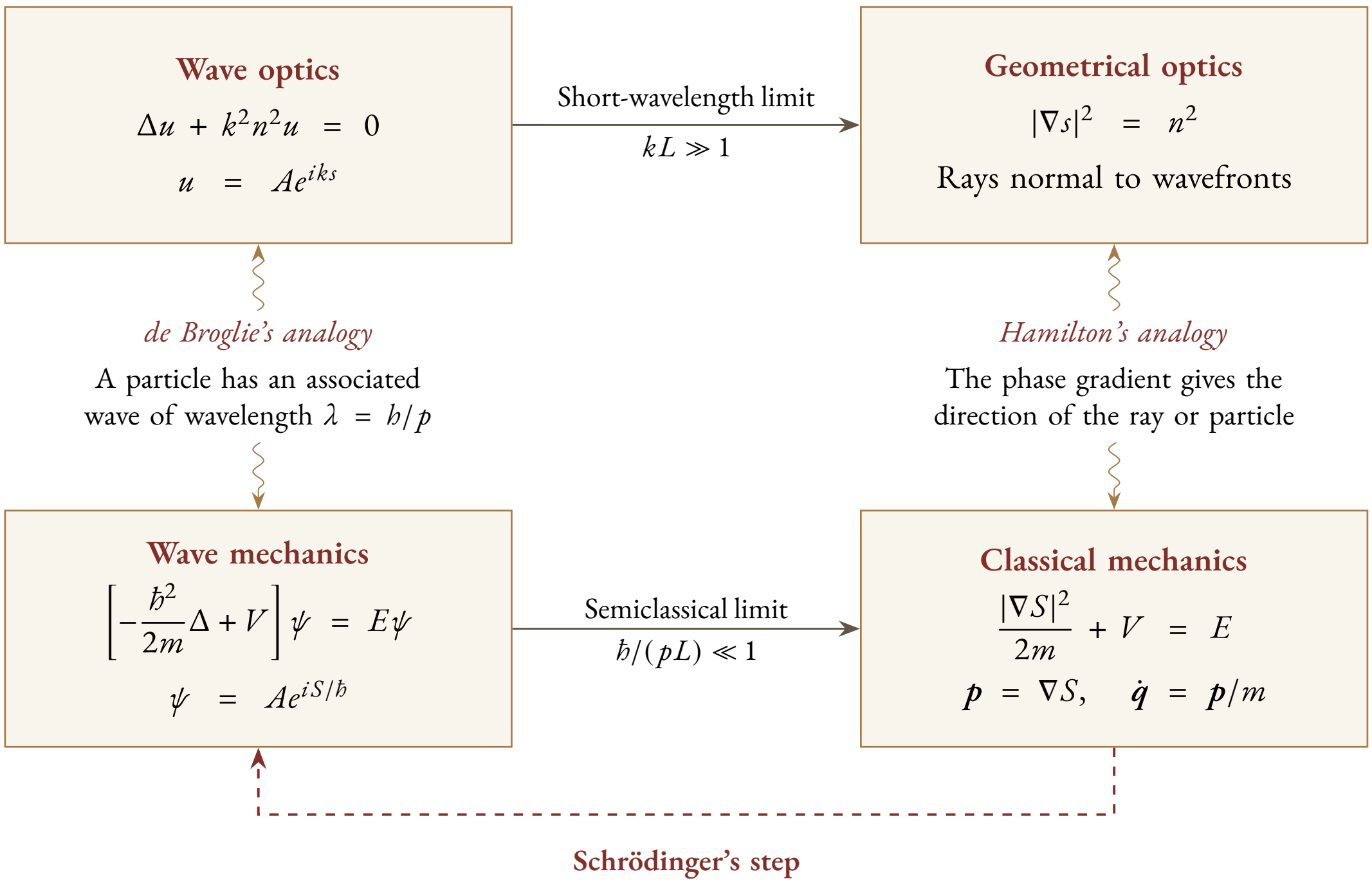
\begin{figure}[!ht]
\centering
\resizebox{0.94\linewidth}{!}{\begin{tikzpicture}[
 font=\small,
 box/.style={draw=Ochre,line width=.55pt,fill=Vellum,align=center,text width=5.05cm,minimum height=2.65cm,inner sep=9pt},
 arr/.style={draw=Muted,-{Stealth[length=2.4mm]},semithick},
 analogy/.style={draw=Ochre,{Stealth[length=2mm]}-{Stealth[length=2mm]},thin,decorate,decoration={snake,amplitude=0.6mm,segment length=2.5mm,pre length=1mm,post length=1mm}},
 lab/.style={align=center,font=\footnotesize,fill=white,inner sep=3pt}]
\node[box] (helm) at (0,0) {\textcolor{Rubric}{\textbf{Wave optics}}\\[5pt]
 $\Delta u+k^2n^2u=0$\\[5pt]
 $u=Ae^{iks}$};
\node[box] (eik) at (9.60,0) {\textcolor{Rubric}{\textbf{Geometrical optics}}\\[5pt]
 $|\nabla s|^2=n^2$\\[5pt]
 Rays normal to wavefronts};
\node[box] (sch) at (0,-5.65) {\textcolor{Rubric}{\textbf{Wave mechanics}}\\[5pt]
 $\displaystyle\left[-\frac{\hbar^2}{2m}\Delta+V\right]\psi=E\psi$\\[5pt]
 $\psi=Ae^{iS/\hbar}$};
\node[box] (hj) at (9.60,-5.65) {\textcolor{Rubric}{\textbf{Classical mechanics}}\\[5pt]
 $\displaystyle\frac{|\nabla S|^2}{2m}+V=E$\\[5pt]
 $\boldsymbol p=\nabla S$, \quad $\dot{\boldsymbol q}=\boldsymbol p/m$};
\draw[arr] (helm.east) -- node[lab,above] {Short-wavelength limit} node[lab,below] {$k L\gg1$} (eik.west);
\draw[arr] (sch.east) -- node[lab,above] {Semiclassical limit} node[lab,below] {$\hbar/(pL)\ll1$} (hj.west);
\draw[analogy] (eik.south) -- node[lab,text width=5.1cm] {\textcolor{Rubric}{\itshape Hamilton's analogy}\\[3pt]The phase gradient gives the\\direction of the ray or particle} (hj.north);
\draw[analogy] (helm.south) -- node[lab,text width=5.1cm] {\textcolor{Rubric}{\itshape de Broglie's analogy}\\[3pt]A particle has an associated\\wave of wavelength~$\lambda = h/p$} (sch.north);
\draw[arr,draw=Rubric,dashed,thick] (hj.south) -- ++(0,-0.75) -| (sch.south);
\node[lab,text width=10.6cm] at (4.8,-8.29) {\textcolor{Rubric}{\textbf{Schrödinger's step}}};
\end{tikzpicture}}
\caption{The optical route to the Schrödinger equation. At short wavelengths the Helmholtz equation reduces to the eikonal equation. Likewise, for de Broglie wavelengths small compared with the relevant length scales, the Schrödinger equation reduces to the Hamilton--Jacobi equation. The hard part was to go the other way. Hamilton's analogy and de Broglie's idea suggested how to do it.}
\label{fig:optics}
\end{figure}

We substitute~\eqref{eq:psiapprox} and keep the leading term in the semiclassical approximation. The small dimensionless parameter here is $\hbar/(pL)\ll1$, where $p=\sqrt{2m(E-V)}$ is the local magnitude of the momentum and $L$ is the characteristic length over which the amplitude and momentum vary.\footnote{Applied to the Schrödinger equation, the analogous procedure goes by the name of the WKB approximation and gives a semiclassical description of quantum systems.} Repeating the calculation we did for light, we find to leading order in inverse powers of Planck's constant
\begin{equation}
- \frac{1}{\hbar^2} [\boldsymbol{\nabla} S(\boldsymbol{q})]^2 + K(\boldsymbol{q})  = 0.
\end{equation}
Comparison with the Hamilton--Jacobi equation~\eqref{eq:hjnr} fixes the leading term in $K$. The simplest choice that does the job is $K(\boldsymbol q)=2m(E-V(\boldsymbol q))/\hbar^2$. And there we are. We have arrived at the famous time-independent Schrödinger equation,
\begin{equation}
\label{eq:rsbez}
\keyequation{\left[- \frac{\hbar^2}{2m}\Delta  + V(\boldsymbol{q}) \right] \psi(\boldsymbol{q}) = E \psi(\boldsymbol{q}).}
\end{equation}
Figure~\ref{fig:optics} summarises this argument.

Does agreement with classical mechanics single out this particular equation? Strictly speaking, no. We could add terms that vanish in the classical limit and still recover exactly the same Hamilton--Jacobi equation. The optical analogy gives us a good physical reason for choosing this equation but falls short of a rigorous derivation. Hence the dashed arrow in Fig.~\ref{fig:optics}.

\begin{samepage}Putting time back in is quite natural once we recall the time-dependent Hamilton--Jacobi equation~\eqref{eq:hj} we started with. At fixed energy the time dependence of $S$ comes entirely from the term $-Et$, so $E=-\partial_t S(\boldsymbol q,t)$. For a state of definite energy (a stationary state) we therefore write
\begin{equation}
\psi(\boldsymbol{q},t) = \psi(\boldsymbol{q})e^{- \frac{i}{\hbar} E t},
\end{equation}
so we can replace $E\psi$ in~\eqref{eq:rsbez} by $i\hbar\partial_t\psi$. This gives the familiar time-dependent Schrödinger equation,
\begin{equation}
i\hbar\frac{\partial\psi(\boldsymbol{q},t)}{\partial t}=\left[-\frac{\hbar^2}{2m}\Delta+V(\boldsymbol{q})\right]\psi(\boldsymbol{q},t).
\end{equation}\end{samepage}

For all the differences in language, Schrödinger's and Heisenberg's approaches are equivalent, as Schrödinger himself was quick to realise and to explain in detail~\cite{Schrodinger1926Equivalence}. The key was to see that Heisenberg's matrices represent operators acting on wave functions. The eigenvectors we find by solving Heisenberg's matrix equations correspond to the eigenfunctions of the wave equation.

\Needspace{14\baselineskip}
In Schrödinger's language, for instance, the momentum operator takes the form $\hat p_i=(\hbar/i)\,\partial/\partial q_i$. This differentiation operator and the operator of multiplication by the corresponding coordinate satisfy precisely the same commutation relation as Heisenberg's $\hat q_i$ and $\hat p_i$. Here is how far apart the two theories had seemed to Schrödinger himself.
\begin{quote}
Above all, however, the departure from classical mechanics in the two theories seems to occur in diametrically opposed directions. In Heisenberg's work the classical continuous variables are replaced by systems of discrete numerical quantities (matrices), which depend on a pair of integral indices, and are defined by \emph{algebraic} equations. The authors themselves describe the theory as a ``true theory of a discontinuum''. On the other hand, wave mechanics shows just the reverse tendency; it is a step from classical point-mechanics towards a \emph{continuum-theory}. In place of a process described in terms of a finite number of dependent variables occurring in a finite number of total differential equations, we have a continuous \emph{field-like} process in configuration space, which is governed by a single \emph{partial differential} equation, derived from a principle of action. This principle and this differential equation replace the equations of motion and the quantum conditions of the older ``classical quantum theory''.
\credit{E.~Schrödinger, 1926~\cite[pp.~734--735]{Schrodinger1926Equivalence}, English translation~\cite[pp.~45--46]{Schrodinger1928}}
\end{quote}

This second duality is more than a historical curiosity. We still do our calculations in two equivalent pictures. In the Heisenberg picture we follow the observables (the operators representing physical quantities) as they evolve in time. In the Schrödinger picture we follow the state of the system (its wave function).

\clearpage\chaptertitle{Midlife crises}{1927--present}{A philosophical duality --- the observer and the observed}

By now we had a consistent mathematical formalism and could do very precise quantum calculations. Just what the mathematical objects we were juggling meant in physical terms was another matter. Above all, \emph{what is the wave function $\psi$?}

From the outset Schrödinger took the wave function to describe a real smearing out of the system in configuration space. And he meant us to take that smearing out quite seriously.
\begin{quote}
This rule is now equivalent to the following conception, which allows the true meaning of $\psi$ to stand out more clearly. $\psi\bar{\psi}$ is a kind of weight-function in the system's configuration space. The wave-mechanical configuration of the system is a superposition of many, strictly speaking of all, point-mechanical configurations kinematically possible. Thus, each point-mechanical configuration contributes to the true wave-mechanical configuration with a certain weight, which is given precisely by $\psi\bar{\psi}$.

If we like paradoxes, we may say that the system exists, as it were, simultaneously in all the positions kinematically imaginable, but not ``equally strongly'' in all. In macroscopic motions, the weight-function is practically concentrated in a small region of positions, which are practically indistinguishable. The centre of gravity of this region in configuration space travels over distances which are macroscopically perceptible.
\credit{E.~Schrödinger, 1926~\cite[pp.~134--135]{Schrodinger1926IV}, English translation~\cite[p.~120]{Schrodinger1928}}
\end{quote}
You can also see here that Schrödinger was well aware he owed us an explanation of how something so fundamentally ``smeared out'' could behave classically on a macroscopic scale.

Born explored the probabilistic interpretation of $\psi$ in detail in his papers on scattering~\cite{Born1926a,Born1926b}. He wanted the wave function to help him calculate probabilities and was reluctant to grant it too much reality of its own. He invoked an idea he attributed to Einstein, that of a ``ghost field'' (today we might speak of a \emph{pilot wave}) which determines the probabilities for the motion of the quanta while carrying neither energy nor momentum itself.
\begin{quote}
I shall recall a remark that Einstein made about the behavior of the wave field and light quanta. He said that perhaps the waves only have to be wherever one needs to know the path of the corpuscular light quanta, and in that sense, he spoke of a ``ghost field.'' It determines the probability that a light quantum --- viz., the carrier of energy and impulse --- follows a certain path; however, the field itself is ascribed no energy and no impulse.
\credit{M.~Born, 1926~\cite[pp.~803--804]{Born1926b}, trans. D.~H. Delphenich}
\end{quote}
For an explicit statement that $|\psi|^2$ is a probability density in configuration space, look also at Pauli's 1927 paper on paramagnetism. You will find it tucked away in a footnote~\cite[p.~83, footnote~1]{Pauli1927}.

The philosophical debate over the \emph{reality} of the wave function and what to make of quantum mechanics came to a head at the famous Fifth Solvay Conference in Brussels in 1927. As Heisenberg tells the story, Einstein would serve up a fresh thought experiment at breakfast to show that the uncertainty principle couldn't possibly be right. By suppertime Bohr would have his counterargument ready~\cite[p.~80]{Heisenberg1971}.\footnote{For a detailed account of these debates and a rich collection of original papers on the measurement problem in quantum mechanics, see Wheeler and Zurek~\cite{WheelerZurek1983}.}

\begin{samepage}I shall spare you the long and intricate history of the disputes over how to interpret quantum mechanics. Let me pick out just one issue which, I think, lies at the root of most of the friction between the various interpretations. It is a deeply philosophical one, bound up with the very way we come to know things. More concretely, I mean the distinction we draw between the observer and the world observed.\par\end{samepage}

Most of the physicists around Bohr, associated with what came to be called the Copenhagen interpretation, took an operational view. Quantum mechanics allows us to predict the probabilities of events we can observe~\cite{Bohr1928}. It thus gives us a way of relating, quantitatively, the results of different observations of the world around us. We can describe the interaction of a system with a measuring device quantum mechanically. But how do we account, within that description, for getting a single result?

Of course, we can treat the measuring device, and even the observer, as quantum systems too. In this way of looking at things, however, we have just adopted the point of view of \emph{another observer}, whom we have now left out of the description. I think this leaves the description incomplete. Try as we might, we never quite get ``everything'' in.

Much of what separates the interpretations of quantum mechanics comes down to whether this difficulty is fundamental or merely a temporary shortcoming of the theory. The Copenhagen interpretation suggests that all we can talk about are the relations between the observer and the rest of the universe. A modern development of some of these ideas, the relational interpretation~\cite{Rovelli1996}, allows \emph{any} physical system to play the part of the observer. We are still left with the difficulty of giving a full account of such a relation ``from the outside'', without specifying the observer relative to whom we are giving it. The very demand that we do so may even be meaningless.

This reminds me of something that crops up in the foundations of mathematics. We know from Gödel's incompleteness theorems~\cite{Godel1931} that any consistent formal system whose axioms can be enumerated algorithmically and which contains a sufficiently rich fragment of arithmetic has statements that can be neither proved nor disproved within the system. In Gödel's proof we use arithmetic to encode statements and proofs. This lets us construct arithmetical statements about the provability of arithmetical statements, in particular about \emph{their own (un)provability}! That is how incompleteness creeps in.

Think of an observer who builds up a whole set of concepts from observations of the outside world and then tries to use those very concepts to describe the act of observing. I am, of course, merely drawing a philosophical analogy here. The observer's attempt at self-knowledge may remind us of self-reference in logic, but clearly Gödel's theorem does not give us a \emph{proof} that a physical theory is incomplete. Still, the question remains. Do we have to settle for an incomplete description of the quantum world, much as we have learnt to live with incompleteness in mathematics?

\Needspace{14\baselineskip}
A good many physicists believe we don't. Some pin their hopes for a complete description on hidden-variable theories. One of the best known is Bohm's theory~\cite{Bohm1952I,Bohm1952II}. Here we specify both the wave function and the actual positions of the particles. The wave function guides the particles, whose motion is deterministic. For a many-particle system, the wave function lives in configuration space and remains an indispensable part of the description. This gives us a realist quantum theory in which a measurement is an ordinary physical interaction and the observer plays no special role.

The price we pay is explicit nonlocality. How one particle moves can depend on the configuration of other particles a long way away. The experimentally observed violations of Bell's inequalities~\mbox{\cite{Bell1964,Hensen2015}} rule out local hidden-variable models. So if you go along with Bohm, you have to make your peace with a universe criss-crossed by invisible strings through which particles can instantaneously influence one another's motion at a distance.

\begin{samepage}Another proposal is the many-worlds interpretation, which grew out of the work of Everett~\cite{Everett1957}. The observer is part of the quantum description and becomes entangled with the system under study in the course of a measurement. The joint state evolves without ever collapsing. The initial state and the dynamics determine the components corresponding to the different measurement outcomes. In later developments of this interpretation, decoherence due to interaction with the environment~\cite{Zurek1982} explains why these ``branches'' of the state go their separate ways, to a very good approximation. The many-worlds interpretation has had a particularly warm reception in science fiction, both on screen and in print. Personally, I find its ``gargantuan ontology'' rather off-putting.\par\end{samepage}

I shall make no attempt to convert you to the one true interpretation, for the simple reason that I have yet to be won over by any of them myself. My sympathies, though, lie with the one I started with. We observe the universe ``from the inside'' and so, inevitably, leave some part of it out of our description. To my mind, this limitation is fundamental.

Let me close by wishing quantum mechanics as few more years of life as possible. (I make no secret of the fact that I would dearly love to live to see another scientific upheaval on the scale of the birth of quantum theory.) I leave you with a summing-up of these philosophical matters by someone with a good deal more artistry and charisma than I can muster. I hope it will also tempt you to read more by this rather unconventional author, whom you might not immediately associate with quantum physics.
\begin{quote}
	Even more glaring in microphysics is the problem of the observer in connection with the explicit requirement to take into account only what is observable. The [...] observer has not only slipped in here [...], he has simply lounged into the equations in question as in armchairs [...]. The observer [...] must be accepted as a necessary external element of the physicalist view, which thereby loses its character of absolute pseudo-objectivity [...] The enemy of pure physicalism, whose apparent defeat was once the illusory triumph of materialism, is already inside the fortress. 
\credit{S.~I. Witkiewicz, 1937~\cite{Witkiewicz2014}\footnotemark}
\end{quote}
\footnotetext{Translated from the Polish by Marek {\'S}redniawa.}

\clearpage
\bibliographystyle{unsrtnat}
\bibliography{references}

\end{document}